%% file: main.tex
\pdfoutput=1
\documentclass[letterpaper,10pt]{article}
\usepackage{fullpage}

\usepackage[dvipsnames]{xcolor}

\usepackage{float}
\usepackage{algorithm}
\usepackage[noend]{algpseudocode}

\usepackage[pdftex,bookmarks=true,pdfstartview=FitH,colorlinks,linkcolor=Cerulean,filecolor=Cerulean,citecolor=Cerulean,urlcolor=Cerulean,backref=page]{hyperref}

\usepackage{charter}
\usepackage{amsmath}
\usepackage{amssymb}
\usepackage{amsthm}
\usepackage{amsfonts}
\usepackage{pifont}
\usepackage{enumitem}
\usepackage{url}
\usepackage{makecell}
\usepackage{authblk}
\usepackage[capitalise]{cleveref}
\usepackage[
lambda,
operators,
advantage,
sets,
adversary,
landau,
probability,
notions,	
logic,
ff,
mm,
primitives,
events,
complexity,
asymptotics,
keys,
oracles]{cryptocode}
\usepackage{tabularx}
\usepackage{tabularray}
\UseTblrLibrary{booktabs}

\usepackage{aliascnt}
\newtheorem{theorem}{Theorem}
\newcommand{\sharedtheorem}[2]{%
  \newaliascnt{#1}{theorem}\newtheorem{#1}[#1]{#2}\aliascntresetthe{#1}%
  \crefname{#1}{#2}{#2s}}
\sharedtheorem{claim}{Claim}
\sharedtheorem{remark}{Remark}
\sharedtheorem{lemma}{Lemma}
\sharedtheorem{definition}{Definition}

\input{macros.tex}

\title{Short Signature-Free Transactions in Byzantine Consensus}

\begin{document}
\date{}

\author{Patrick O'Grady}
\author{Guru-Vamsi Policharla}
\affil{Commonware, Inc.}

\maketitle

\input{abstract.tex}
\input{introduction}
\input{model}

\input{construction}

\input{tags}

\section*{Acknowledgements}
We thank Andrew Lewis-Pye for valuable feedback.

\bibliographystyle{alpha}
\bibliography{abbrev3,crypto,extra,ai-extra}

\end{document}

%% file: macros.tex
\def\cT{{\mathcal{T}}}
\def\cU{{\mathcal{U}}}

\newcommand{\PRF}{\mathsf{PRF}}
\newcommand{\Trunc}{\mathsf{Trunc}}
\newcommand{\Encode}{\mathsf{Encode}}
\newcommand{\tg}{\mathsf{tg}}
\newcommand{\Bin}{\mathrm{Bin}}

\newcommand{\lv}[1]{\mathtt{#1}}
\newcommand{\fn}[1]{\mathtt{#1}}
\newcommand{\proc}[1]{\text{#1}}
\newcommand{\mt}[1]{\text{#1}}
\newcommand{\fld}[1]{.\text{#1}}

\newcommand{\lead}{\fn{lead}}
\newcommand{\GST}{\text{GST}}
\newcommand{\Tr}{\text{Tr}}
\newcommand{\tr}{\text{tr}}
\newcommand{\plog}[1]{\text{log}_{#1}}

\newcommand{\vote}{\mt{vote}}
\newcommand{\finalise}{\mt{finalise}}
\newcommand{\dummy}[1]{\bot_{#1}}

\newcommand{\Chk}{\lv{Chk}}
\newcommand{\yes}{\mathsf{yes}}
\newcommand{\no}{\mathsf{no}}
\newcommand{\und}{\mathsf{undecided}}
\newcommand{\qfast}{n-f}
\newcommand{\qaccf}{2f+1}

\newcommand{\algrule}{\Statex \hrulefill}

%% file: abstract.tex
\begin{abstract}
    User signatures on transactions dominate the bandwidth of a post-quantum blockchain, as standardized signature schemes are over $10\times$ larger than their elliptic-curve counterparts.
    We revisit an idea that dates back to PBFT, in which a user shares a symmetric key with every validator and authenticates a transaction with one message authentication code (MAC) per validator.
    We make two observations.
    First, each validator verifies only its own MAC, so the proposer can send each validator that one MAC instead of broadcasting all of them.
    Second, we show that by carefully designing the underlying consensus protocol, it is possible to securely truncate each MAC to just a few bits.
    Together, these observations reduce the data each validator receives per transaction from a post-quantum signature to a few-bit tag, which is far shorter than even an elliptic-curve signature.
    We integrate this idea into Simplex (Chan-Pass TCC '23), for $n\geq 5f+1$, without introducing any additional rounds of communication.
\end{abstract}

%% file: introduction.tex
\section{Introduction}
Standardized post-quantum signatures like ML-DSA~\cite{FIPS204,TCHES:DKLLSS18} are over $10\times$ larger than the elliptic-curve signatures in use today. Combined with the absence of comparably efficient aggregate or threshold signatures, this leads to significantly higher bandwidth requirements when migrating blockchains to the post-quantum setting.
Concretely, this manifests in three places:
\begin{enumerate}
    \item signatures exchanged during the consensus protocol between validators
    \item signatures on finalized blocks, affecting certificate sizes and light clients
    \item signatures by users on transactions they send
\end{enumerate}
The first two settings have received growing attention in recent years. Validators can jointly produce one short signature with lattice-based threshold signatures~\cite{ACNS:BenKrePei13,C:BGGJKR18,EC:DKMMPS24,C:EspKatTak24,SP:BKLMTT25,PKC:PinNio25} or multi-signatures~\cite{PKC:DOTT21,C:Chen23,CCS:FleSimZha22,CCS:FHSZ23,CCS:LESSS26,cryptoeprint:2026/2121}, and individual signatures can be aggregated with post-quantum succinct arguments~\cite{ASIACCS:KCLM22,C:AABKT24,CiC:DKKW25,cryptoeprint:2026/2501}, whose underlying proof systems are becoming increasingly efficient~\cite{C:BeuSei23,C:NguSei24,EC:ACFY25,cryptoeprint:2026/1329,cryptoeprint:2026/1983}. 
The third setting has received limited attention, even though it impacts bandwidth requirements the most! 

Recall that in modern consensus protocols, a proposer collects $B$ transactions into a block and disseminates it, so that each of the $n$ validators receives the block, together with the signatures of the users on its transactions. 
The validators then vote on the block, in which each validator sends a signed vote to all others, and the block is finalised once enough validators have voted for it. For every block, a validator thus receives $B$ signatures of users and on the order of $n$ signatures from other validators. Over the whole network, this amounts to $nB$ signatures of users against $n^2$ signatures of validators. The signatures of the validators thus account for an $n/(B+n)$ fraction of the bandwidth spent on signatures, which is negligible when $B\gg n$. The signatures of the users, in contrast, make up most of the block, since a signature is typically much larger than the transaction that it signs: an ML-DSA-44 signature has 2{,}420 bytes, whereas a simple payment takes on the order of a hundred bytes.

On the surface, there appears to be very little flexibility beyond choosing a different signature scheme or aggregating the signatures of users with succinct arguments~\cite{ASIACCS:KCLM22,EIP8288}. In this work, we investigate whether it is possible to do better by avoiding signatures entirely.

\paragraph{MACs in PBFT.} PBFT~\cite{Castro_2002}, and follow up work~\cite{CMLRS06}, authenticate requests (transactions) with message authentication codes (MACs), as signatures were considered slow and expensive. In PBFT, each user shares a symmetric key with every validator and attaches to its request a vector of MACs, with one entry per validator. 
However, a MAC only convinces the validator that holds the corresponding key. A faulty user can thus send MACs that are correct for some validators and incorrect for others, in which case the validators disagree on whether the request is authentic. PBFT reconciles this inside its agreement protocol, where a validator treats a request as authentic once $f+1$ validators vouch for it.

\paragraph{A modern version.} We revisit this idea for modern blockchain protocols for a slightly different reason: post-quantum signatures are too big. A MAC relies only on symmetric primitives and thus remains at 16 bytes (for NIST level I security~\cite{NISTPQC16}), far shorter than any post-quantum signature. At first glance, there does not seem to be any advantage because a transaction carries $n$ MACs -- one for each validator. However, each validator only cares about the MAC that was computed for it. In many modern consensus protocols the validators exchange votes directly, and thus already maintain connections to one another. So the proposer of a block can send each validator its designated MACs, separately from the block. Each validator then receives a single MAC (16 bytes) per transaction, whereas a signature would have to be sent in full to all $n$ validators.

All that remains is to reconcile inconsistent MACs from malicious users. PBFT's rule does not carry over to arbitrary protocols, as it is woven into PBFT's own agreement messages. Below we sketch a protocol making black-box use of state machine replication (SMR)~\cite{Schneider90,LewisPye26} by ordering validator reports alongside the transactions. We observe that it is sufficient for the validators to agree on two things, namely an ordering of transactions chosen by the proposer, and whether a sufficient number of validators vouch for each of them. All validators then come to the same conclusion on whether to execute a transaction or discard it.
\begin{enumerate}
    \item A user sends its transaction and its $n$ MACs to a single validator -- the \emph{proposer}.
    \item The proposer signs a batch of transactions, without their MACs, and submits the batch to the SMR protocol. It also sends each validator its own MACs directly.
    \item Each validator checks its MACs and submits a signed \emph{report} to the SMR protocol, which states for each transaction of the batch whether the validator vouches for it.
    \item A transaction is \emph{accepted} if at least $f+1$ out of the first $n-f$ reports on its batch vouch for it. Accepted transactions are executed, and all others are discarded.
\end{enumerate}
Since all validators see the same batches and reports in the same order, they accept the same transactions. The threshold of $f+1$ ensures that at least one correct validator vouches for every accepted transaction. With $n\geq 3f+1$, a transaction that a correct user submits to a correct proposer is accepted, since at least $n-2f\geq f+1$ of the first $n-f$ reports come from correct validators.

This simple protocol is already interesting, since it saves on communication. For each transaction, the user sends $n$ MACs, and each validator receives one MAC and $n$ report bits, in place of a signature. With 128-bit MACs this is $n(256+n)$ bits in total, that is, $256+n$ bits per validator. An Ed25519 signature has 512 bits, so the protocol is competitive with elliptic-curve signatures for up to $n=256$ validators. Post-quantum signatures are far larger, at 5{,}328 bits for Falcon-512 and 19{,}360 bits for ML-DSA-44, and the savings grow accordingly. The signatures on batches and reports are shared by all transactions of a batch.

\paragraph{Two annoyances.} The protocol above has two drawbacks.
\begin{itemize}
    \item \emph{Communication to the proposer.} A user sends $n$ MACs with every transaction. Even at $n=256$ this is 4~KB, which is larger than an ML-DSA-44 signature (2{,}420 bytes).
    \item \emph{Latency.} A transaction is accepted only after its batch, and then the reports on it, have been ordered through the SMR protocol. This at least doubles the latency of the underlying protocol, whereas we would like to match the latency of the best known protocols, such as Simplex~\cite{TCC:ChaPas23}.
\end{itemize}

\paragraph{Our solution.} We address the first drawback with short tags. We replace each MAC by a tag of only $t$ bits, for a small $t$. A single tag can be guessed with probability $2^{-t}$, and thus the approval of one correct validator no longer means much. However, a transaction is accepted only if many validators approve it. A forger must therefore guess the tags of several correct validators at once. In our protocol it must guess $f+1$ tags. We show in \cref{sec:tags} that $t=13$ then suffices for $n=256$, at 128-bit security and up to $2^{60}$ transactions. This can be brought down further to $t=7$ if the tags are bound to a proposer. A user then sends 416 bytes of tags with a transaction, or 224 bytes if the tags are bound to a proposer, whereas a Falcon-512 signature has 666 bytes and an ML-DSA-44 signature has 2{,}420 bytes. Each validator receives only its own tag for a transaction, that is, 13 or 7 bits in place of a large signature.

We address the second drawback by carrying the reports inside the votes of Simplex~\cite{TCC:ChaPas23} (\cref{sec:construction}), similar to PBFT~\cite{Castro_2002}. A validator's vote for a block carries its report on the transactions of the block. The report lists only the transactions that the validator rejects, so it is empty when the validator approves every transaction. If $n-f$ votes approve a transaction, or $n-f$ votes reject it, then its outcome is known as soon as the block is finalized, which is identical to the latency of Simplex.\footnote{DispersedSimplex~\cite{Shoup24} distributes the block with erasure coding and has the same latency as Simplex~\cite{TCC:ChaPas23}, since a validator votes as soon as it receives its fragment of the block. It is expected to outperform Simplex in practice, as it uses the bandwidth of the network much more effectively. In our protocol, a validator needs the full block to check its tags. Using erasure coding in our protocol would therefore add an extra round compared to DispersedSimplex.} 

However, the votes need not agree. A faulty user or proposer can supply tags that are correct for some validators only, and a faulty validator can simply lie in its report. 
The transaction then remains undecided, as a validator cannot settle it from the votes that it happens to have received when other validators may have received different ones.
The validators must therefore agree on a single set of votes. To this end, the next proposer includes a notarisation of the block, which consists of $n-f$ votes for it, in its own proposal, and the transaction is accepted if at least $2f+1$ of these votes approve. 

Our protocol requires $n\geq 5f+1$, whereas Simplex requires only $n\geq 3f+1$, and the additional validators serve two purposes. First, they ensure that the two ways of deciding a transaction never disagree. Suppose that $n-f$ votes approve a transaction, so that some validator accepts it at once. At least $n-2f$ of these votes come from correct validators, and a notarisation can omit at most $f$ of them, so it contains at least $n-3f$ approvals. Suppose instead that $n-f$ votes reject the transaction. Then at most $2f$ validators can approve it, and a notarisation contains at most $2f$ approvals. The threshold of $2f+1$ approvals thus gives the same outcome in both cases, provided that $n-3f\geq 2f+1$.
Second, they make short tags possible, as with $n=3f+1$ the threshold could be at most $f+1$, and a forger that controls $f$ validators would only have to guess a single tag.

\paragraph{Validator Rotation.} Signature-based authentication just requires the user to sample a public key. But with MAC-based authentication the user must establish a shared secret key with every validator. Moreover, validators periodically join/leave the system, in which case users must establish shared keys with new validators. There are many ways to solve this problem. The simplest mechanism is for all parties -- validators and users -- to publish a long-lived public key and use non-interactive key exchange~\cite{DifHel76,PKC:FHKP13,AC:CLMPR18,C:BBRS26,cryptoeprint:2026/2377,USENIX:GKQMS24,USENIX:LiZhaLai26}. At the epoch boundaries, when validators join/leave the system, users simply download the updated list of validator public keys. Alternatively, using standard public key encryption, users can encrypt the shared secret key to validators as part of their first transaction in an epoch. 

%% file: model.tex
\section{State Machine Replication with Authenticated Inputs} \label{sec:model}

State machine replication (SMR) is typically defined for transactions that come with signatures. In their absence, the protocol must guarantee that a malicious party cannot take actions on behalf of an honest party. We extend the definition of SMR~\cite[Section~7.3]{LewisPye26} with users and one further requirement of Input Authenticity which can be trivially satisfied using signatures.

\paragraph{Parties.} A set $\Pi=\{p_1,\ldots,p_n\}$ of processors, at most $f$ of which are Byzantine, and a set $\cU$ of users, any number of which are Byzantine. The other processors and users are \emph{correct}. A protocol specifies instructions for processors and for users.

\paragraph{Network.} The network is partially synchronous~\cite{PODC:DwoLynSto84}. Time is divided into time-slots. There is a known bound $\Delta$ and an unknown time-slot $\GST$ such that a message sent at time-slot $s$, by a correct party to a correct processor, is received by time-slot $\max\{s,\GST\}+\Delta$. There is a point-to-point authenticated channel between every two processors, and from every user to every processor.

\paragraph{Transactions.} $\cT$ is a set of \emph{transactions} that is known to the protocol. Each $\tr\in\cT$ names a user $u(\tr)$, its \emph{sender}. Transactions are not signed.

\paragraph{Submitting.} At any time-slot, a correct user $u$ may be given the input $\proc{submit}(\tr,p_k)$, for a transaction $\tr$ with $u(\tr)=u$ and a processor $p_k$. It then computes an \emph{authorization} $\sigma$, as the protocol specifies, and sends $(\tr,\sigma)$ to $p_k$.

\paragraph{Adversary.} The adversary controls the Byzantine processors and users, gives the correct users their inputs, and schedules the delivery of messages, subject to the bound above. The sets of Byzantine processors and users are fixed before the execution. All parties and the adversary run in time polynomial in a security parameter $\secpar$.

\paragraph{Logs.} For sequences $L$ and $L'$, we write $L\preceq L'$ if $L$ is a prefix of $L'$. In an execution, $M_i(t)$ is the set of messages received by $p_i$ by time-slot $t$, and $M^*$ is the set of all messages received by any processor. The protocol specifies a function $F$ that maps any set of messages $M$ to a sequence of distinct transactions, each contained in a message of $M$. The log of $p_i$ at time-slot $t$ is $\plog{i}(t)=F(M_i(t))$.

\begin{definition}[SMR with authenticated inputs] \label{def:asmr}
Consider the following requirements on an execution, for all sets of messages $M_1$ and $M_2$, processors $p_j$, and transactions $\tr$:
\begin{itemize}
    \item \emph{Consistency.} If $M_1\subseteq M_2\subseteq M^*$, then $F(M_1)\preceq F(M_2)$.
    \item \emph{Liveness.} If $u(\tr)$ is correct and submits $\tr$ to a correct processor, and $p_j$ is correct, then $\tr\in F(M_j(t))$ for some $t$.
    \item \emph{Input Authenticity.} If $u(\tr)$ is correct and $\tr\in F(M_1)$, where $M_1\subseteq M^*$ and every message in $M_1$ is received by time-slot $t$, then $u(\tr)$ must have submitted $\tr$ to some processor by time-slot $t$.
\end{itemize}
A protocol solves \emph{SMR with authenticated inputs} with \emph{authenticity error} $\epsilon$ if, for every adversary, Consistency and Liveness hold with all but negligible probability in $\secpar$ and, for every $Q$, the probability that Input Authenticity fails in an execution with at most $Q$ transactions contained in the messages of $M^*$ is at most $\epsilon(Q)$.
\end{definition}

%% file: construction.tex
\section{Construction} \label{sec:construction}
We consider the model of \cref{sec:model} with $n\geq 5f+1$.

We use a signature scheme that is perfectly correct and existentially unforgeable under chosen-message attacks, and a publicly known collision-resistant hash function $H$. Before the execution, a trusted setup generates a pair of signature keys for each processor, gives the processor its secret key, and publishes the public key. It also samples a uniform key $K_{u,i}\in\{0,1\}^{\secpar}$ for each user $u\in\cU$ and each processor $p_i$, and gives it to $u$ and $p_i$. In practice, this can be realized efficiently using a non-interactive key exchange~\cite{DifHel76,PKC:FHKP13,USENIX:GKQMS24}.

Finally, we use a pseudorandom function $\PRF\colon\{0,1\}^{\secpar}\times\{0,1\}^*\to\{0,1\}^{\secpar}$. That is, for a uniform key $K\in\{0,1\}^{\secpar}$ and every adversary $\adv$ with access to an oracle,
\[
\Big|\Pr\big[\adv^{\PRF(K,\cdot)}=1\big]-\Pr\big[\adv^{\mathsf{rand}(\cdot)}=1\big]\Big|\leq\negl,
\]
where $\mathsf{rand}$ is a random function from $\{0,1\}^*$ to $\{0,1\}^{\secpar}$. We also use a function $\Trunc_t$ that outputs the first $t$ bits of its input, where $t\leq\secpar$.

\paragraph{Tags.} To submit a transaction $\tr$ to $p_k$, its sender $u=u(\tr)$ computes a \emph{tag} for each processor $p_i$ as
\[
\tg_i=\Trunc_t(\PRF(K_{u,i},\tr)),
\]
and sends $p_k$ the \emph{submission} $(\tr,\tg_1,\ldots,\tg_n)$. The authorization of \cref{sec:model} is thus $\sigma=(\tg_1,\ldots,\tg_n)$. We call $p_k$ a \emph{proposer} of $\tr$. The tags do not depend on $p_k$, so a user can submit the same transaction to several processors. In \cref{sec:opt}, we outline an optimization that allows us to shorten tags if they are allowed to depend on $p_k$. But this requires the user to know the identity of the processor that will include its transaction or send separate tags for every processor that can include it.

\paragraph{Views and blocks.} The protocol proceeds in views $h=1,2,\ldots$, and view $h$ has a leader $\lead(h)$. Every processor is the leader of infinitely many views. Every message of a processor is signed by it, and each $p_i$ stores every message that it receives in $\lv{S}$, which initially contains the genesis block $b_0$. The genesis block contains no transactions. A processor \emph{disseminates} a message by sending it to every processor, including itself. The dummy block of view $h$ is $\dummy{h}$. Any other block of view $h$ is a tuple $b=(h,H(c),\Tr,R)$ signed by $\lead(h)$, where the \emph{parent chain} $c$ is a sequence $b_0,b_1,\ldots,b_{h-1}$, with each $b_i$ a block or dummy block of view $i$. $\Tr=(\tr_1,\ldots,\tr_m)$ is a sequence of transactions, and $R$ is a notarisation (votes from $n-f$ processors) for the last non-dummy block of $c$ other than $b_0$, or empty if there is none. The genesis block and the dummy blocks are not sent, and we regard them as contained in every set of messages.

\paragraph{Proposals.} $\lead(h)$ sends each $p_j$ the pair $(b,\gamma_j)$, where the \emph{column} $\gamma_j$ lists, for each transaction in $b\fld{Tr}$, the tag $\tg_j$ of its submission. The leader lets $b\fld{Tr}$ consist of the transactions that it has received in a submission from their sender, except those that are already in its log or in a block of the parent chain that it proposed itself.

\paragraph{Votes.} A vote for a block $b$ of view $h$ is $(\vote,h,H(b),\rho)$, where the \emph{report} $\rho$ has an entry $\rho[j]\in\{\yes,\no\}$ for each transaction $\tr_j$ of $b\fld{Tr}$. A report is sent as the list of its entries $j$ with $\rho[j]=\no$, so it is empty when every entry is $\yes$. A vote for $\dummy{h}$ is $(\vote,h,\dummy{h})$. Each processor $p_i$ maintains a partial map $\Chk\colon[n]\times\cT\to\{\yes,\no\}$, initially empty, where $[n]=\{1,\ldots,n\}$. To vote for a block $b$, received from $p_k=\lead(h)$, processor $p_i$ does the following:
\begin{itemize}
    \item For each transaction $\tr_j$ in $b\fld{Tr}$ with $(k,\tr_j)$ not in the domain of $\Chk$:
    \begin{itemize}
        \item if $\gamma_i[j]=\Trunc_t(\PRF(K_{u(\tr_j),i},\tr_j))$, it sets $\Chk[k,\tr_j]:=\yes$.
        \item otherwise, it sets $\Chk[k,\tr_j]:=\no$.
    \end{itemize}
    \item It disseminates $b$ together with the vote $(\vote,h,H(b),\rho)$, where $\rho[j]:=\Chk[k,\tr_j]$ for each $\tr_j$ in $b\fld{Tr}$.
\end{itemize}
Entries of $\Chk$ are never overwritten, so $p_i$ makes one comparison for each leader and transaction.

\paragraph{Notarisations, finalisations and decisions.} Let $b$ be a block of view $h$.
\begin{itemize}
    \item A \emph{notarisation} for $b$ (resp.\ $\dummy{h}$) is a set of $n-f$ votes for $b$ (resp.\ $\dummy{h}$) from distinct processors. A \emph{notarised chain} of length $h$ is a sequence $b_0,b_1,\ldots,b_h$, with each $b_i$, $i\geq 1$, either $\dummy{i}$ or a block of view $i$ with parent chain $b_0,\ldots,b_{i-1}$, together with a notarisation for each $b_i$.
    \item A \emph{finalisation} for $h$ is a set of $n-f$ messages $(\finalise,h)$ from distinct processors.
    \item A transaction $\tr_j$ of $b$ can be \emph{decided} in two ways.
    \begin{enumerate}
        \item A set $V$ of votes for $b$ from distinct processors decides entry $j$ as $v\in\{\yes,\no\}$ if at least $\qfast$ votes in $V$ have $\rho[j]=v$.
        \item A notarisation $R$ for $b$ decides entry $j$ as $\yes$ if at least $\qaccf$ votes in $R$ have $\rho[j]=\yes$, and as $\no$ otherwise. We write $s_R[j]$ for this value.
    \end{enumerate}
\end{itemize}
It is easy to see that both ways of deciding are consistent. 
\begin{itemize}
    \item If any $n-f$ parties vote $\yes$ for a transaction, then at least $n-2f$ honest parties voted $\yes$ for it. Since any notarization contains at least $n-f$ votes, it must contain at least $n-3f \geq 2f+1$ votes for $\yes$.
    \item If any $n-f$ parties vote $\no$ for a transaction, then at least $n-2f$ honest parties voted $\no$ for it. Since any notarization contains $n-f$ votes, it contains at most $2f$ votes for $\yes$ and is hence decided as $\no$.
\end{itemize}

\paragraph{Valid proposals.} Let $(b,\gamma_i)$, with $b=(h,H(c),\Tr,R)$, be the first pair for view $h$ that $p_i$ receives over its channel from $\lead(h)$. It is a \emph{valid proposal} for view $h$ once:
\begin{enumerate}
    \item[(i)] $c$ is a notarised chain of length $h-1$ in $\lv{S}$
    \item[(ii)] $R$ is a notarisation for the last non-dummy block of $c$ other than $b_0$, or empty if there is none
\end{enumerate}

\paragraph{The log.} A set of messages $M$ \emph{finalises} a notarised chain $b_0,\ldots,b_h$ if $M$ contains the chain, with its notarisations, and a finalisation for $h$. Suppose first that the chains that $M$ finalises are prefixes of one another, and let $c_M$ be the longest of them, or $b_0$ if there are none. For a non-dummy block $b$ of $c_M$, the \emph{status} $s^M_b$ of $b$ given $M$ has an entry in $\{\yes,\no,\und\}$ for each transaction of $b\fld{Tr}$:
\begin{itemize}
    \item if at least $\qfast$ votes for $b$ in $M$, from distinct processors, have $\rho[j]=v$, then $s^M_b[j]:=v$
    \item otherwise, if $b'$ is the first non-dummy block after $b$ in $c_M$ and $b'\fld{R}$ is a notarisation for $b$, then $s^M_b[j]:=s_{b'\fld{R}}[j]$
    \item otherwise, $s^M_b[j]:=\und$
\end{itemize}
The log $F(M)$ is obtained by going through the non-dummy blocks $b$ of $c_M$ in order, stopping before the first one whose status has an $\und$ entry. Each transaction $\tr_j$ of $b\fld{Tr}$ with $s^M_b[j]=\yes$ is appended, unless it is already in the sequence. If the chains that $M$ finalises are not prefixes of one another, or votes in $M$ decide an entry in the first way both as $\yes$ and as $\no$, we let $F(M)$ be the empty sequence. Neither happens for $M\subseteq M^*$, by \cref{lem:chains,lem:preservation} below.

The pseudocode is in \cref{alg:main}. Each processor starts by entering view $1$, and its timer $\lv{T}$ counts the time-slots since it was last reset. At each time-slot, the instructions are repeated until none of them applies.

\begin{algorithm}[H]
\caption{The instructions for $p_i$}
\label{alg:main}
\begin{algorithmic}[1]
\Statex \textbf{On entering view} $\lv{h}$:
\State Set $\lv{T}:=0$, $\lv{proposed}:=$ false, $\lv{voted}:=$ false, $\lv{timedout}:=$ false
\algrule
\Statex \textbf{At every time-slot}:
\State Disseminate every newly received notarisation
\If{$p_i=\lead(\lv{h})$, $\lv{proposed}=$ false and $\lv{S}$ contains a notarised chain $c$ of length $\lv{h}-1$}
    \State Let $R$ be a notarisation in $\lv{S}$ for the last non-dummy block of $c$ other than $b_0$, or empty if there is none
    \State Let $\Tr$ be the transactions that $p_i$ has received in a submission from their sender, and that are
    \begin{itemize}[nosep,leftmargin=4.5em]
        \item not in its log $F(\lv{S})$, and
        \item not in a block of $c$ that $p_i$ proposed
    \end{itemize}
    \State Send each $p_j$ the pair $((\lv{h},H(c),\Tr,R),\gamma_j)$; set $\lv{proposed}:=$ true \Comment{Propose}
\EndIf
\If{$\lv{S}$ contains a valid proposal $(b,\gamma_i)$ for view $\lv{h}$, $\lv{voted}=$ false and $\lv{timedout}=$ false}
    \State Compare the tags in $\gamma_i$
    \State Disseminate $b$ and $(\vote,\lv{h},H(b),\rho)$, with $\rho$ the report of $p_i$ on $b$; set $\lv{voted}:=$ true \Comment{Vote}
\EndIf
\If{$\lv{S}$ contains a notarisation for some block of view $\lv{h}$, or for $\dummy{\lv{h}}$} \label{line:notarised}
    \State If it is for a block and $\lv{timedout}=$ false, disseminate $(\finalise,\lv{h})$
    \State Set $\lv{h}:=\lv{h}+1$ and enter view $\lv{h}$ \Comment{Next view}
\EndIf
\If{$\lv{T}=3\Delta$ and $\lv{timedout}=$ false}
    \State Disseminate $(\vote,\lv{h},\dummy{\lv{h}})$; set $\lv{timedout}:=$ true \Comment{Time-out, vote for dummy}
\EndIf
\end{algorithmic}
\end{algorithm}

\input{proof.tex}

%% file: proof.tex
\subsection{Analysis} \label{sec:analysis}
\begin{theorem} \label{thm:main}
Let $f\leq2^t$, and suppose that the signature scheme is existentially unforgeable under chosen-message attacks, $H$ is a collision-resistant hash function, and $\PRF$ is a pseudorandom function. Then \cref{alg:main} solves SMR with authenticated inputs, with authenticity error
\[
\epsilon(Q)=\negl+Q\cdot\Pr[\Bin(n-f,f\cdot2^{-t})\geq f+1].
\]
\end{theorem}
\begin{proof}
Recall that $M^*$ is the set of all messages received by \emph{any} processor. We begin the proof by first ``idealizing'' the signature scheme and hash function.
\begin{lemma}[Signatures and hashes] \label{lem:crypto}
With all but negligible probability in $\secpar$, an execution has the following two properties.
\begin{itemize}
    \item Every message in $M^*$ that carries a valid signature of a correct processor $p_i$ was signed by $p_i$.
    \item No two distinct blocks that are contained in the messages of $M^*$ have the same hash, and neither do two distinct notarised chains in $M^*$.
\end{itemize}
\end{lemma}

\begin{proof}
Both properties follow by direct reductions, which run the execution themselves, including the setup, the correct parties and the adversary. This takes polynomial time. For the first property, the reduction guesses the processor $p_i$, uses the public key that it is given as the public key of $p_i$, and signs the messages of $p_i$ with its signing oracle. A message in $M^*$ that carries a valid signature of $p_i$, and that $p_i$ did not sign, is a forgery. For the second property, the reduction outputs the two blocks or the two sequences, which are a collision for $H$.
\end{proof}

From now on, we consider an execution with the two properties of \cref{lem:crypto}. The statements below therefore hold with all but negligible probability in $\secpar$. Consistency and Liveness are \cref{lem:consistency,lem:liveness} below. Input Authenticity is \cref{lem:forgery}, and \cref{sec:tags} discusses the choice of $t$. We start with two properties of Simplex that our changes preserve. We say that a block or dummy block is \emph{notarised} if $M^*$ contains a notarisation for it.

\begin{lemma}[Chains] \label{lem:chains}
Suppose that a subset of $M^*$ finalises a notarised chain $b_0,\ldots,b_h$. Then $b_h$ is the only block or dummy block of view $h$ that is notarised, and every notarised chain in $M^*$ of length at least $h$ starts with $b_0,\ldots,b_h$.
\end{lemma}

\begin{proof}
A correct processor sends $(\finalise,h)$ only on receiving a notarisation for a block of view $h$ before timing out, and it then leaves view $h$. It therefore never votes for $\dummy{h}$. 
A finalisation for $h$ contains messages $(\finalise,h)$ from $n-f$ distinct processors, at least $n-2f$ of which are from correct processors, none of which votes for $\dummy{h}$. So at most $2f<n-f$ processors vote for $\dummy{h}$, and $\dummy{h}$ is not notarised. Notarisations for two distinct non-dummy blocks of view $h$ would share $n-2f>f$ voters, but this is not possible as correct processors vote for at most one block per view. Hence $b_h$ is a block, and it is the only notarised block of view $h$. A notarised chain of length at least $h$ thus has $b_h$ in position $h$, and the parent chain of $b_h$ is $b_0,\ldots,b_{h-1}$.
\end{proof}

\begin{lemma}[Correct leaders] \label{lem:leaders}
Every correct processor enters every view. Moreover, let $\lead(h)$ be correct, and let the first correct processor to enter view $h$ do so at time $t\geq\GST$. Then $\lead(h)$ proposes a block $b$, and by time $t+4\Delta$ every correct processor holds a finalisation for $h$ and a notarised chain ending in $b$.
\end{lemma}

\begin{proof}
For the first claim, suppose that every correct processor enters view $h$. If none of them received a notarisation for view $h$, they would all vote for $\dummy{h}$ when their timers reach $3\Delta$, and would then receive a notarisation for $\dummy{h}$. So some correct processor receives a notarisation for view $h$. It disseminates a notarisation for view $h$, and every correct processor enters view $h+1$.

For the second claim, let $q$ be the first correct processor to enter view $h$. For each view below $h$, $q$ has disseminated a notarisation. Let $b'$ be the non-dummy block of the highest view that these notarisations are for, or $b_0$ if they are all for dummy blocks. A correct processor voted for $b'$, and so held the parent chain $c'$ of $b'$ as a notarised chain, having disseminated a notarisation for each of its blocks and dummy blocks. Every notarised block was also disseminated by a correct processor that voted for it. Hence by time $t+\Delta$ every correct processor holds the notarised chain of length $h-1$ that consists of $c'$, $b'$ and dummy blocks, and has entered view $h$.

Thus $\lead(h)$ proposes a block $b$ by time $t+\Delta$, extending a notarised chain $c$ that it holds. A notarisation for each block and dummy block of $c$ was disseminated by $\lead(h)$, and the blocks of $c$ by their correct voters, so by time $t+2\Delta$ the pair $(b,\gamma_i)$ is a valid proposal for every correct processor $p_i$. No correct processor times out in view $h$ before time $t+3\Delta$, and until then no block or dummy block of view $h$ other than $b$ can be notarised. So by time $t+2\Delta$ each correct processor has voted for $b$ or has already received a notarisation for $b$. Either way, every correct processor receives a notarisation for $b$ by time $t+3\Delta$. As the instructions handle a notarisation before a time-out, it then sends $(\finalise,h)$, and these $n-f$ messages arrive by time $t+4\Delta$.
\end{proof}

Next, we show that the two ways of deciding a transaction never disagree.
\begin{lemma}[Preservation] \label{lem:preservation}
Let $V$ be a set of votes for $b$ from distinct processors, at least $n-f$ of which have $\rho[j]=v$, and let $\bar v$ be the other value. Then every notarisation $R$ for $b$ decides $j$ as $v$, that is, $s_R[j]=v$, and no set of votes for $b$ from distinct processors contains $n-f$ votes with $\rho[j]=\bar v$.
\end{lemma}

\begin{proof}
Let $C_v$ be the set of correct processors that signed a vote in $V$ with $\rho[j]=v$; then $|C_v|\geq n-2f\geq 3f+1$. A correct processor votes for at most one block per view, so every vote for $b$ signed by a processor in $C_v$ has $\rho[j]=v$. At most $n-|C_v|\leq 2f$ processors are outside $C_v$.

Let $R$ be a notarisation for $b$. Its $n-f$ signers include at least $|C_v|-f\geq 2f+1$ processors of $C_v$. If $v=\yes$, at least $2f+1$ votes in $R$ have $\rho[j]=\yes$. If $v=\no$, the votes in $R$ with $\rho[j]=\yes$ are signed by processors outside $C_\no$, so there are at most $2f$ of them. Either way, $s_R[j]=v$.

Let $V'$ be a set of votes for $b$ from distinct processors. The votes in $V'$ with $\rho[j]=\bar v$ are signed by processors outside $C_v$, so there are at most $2f<n-f$ of them.
\end{proof}

\begin{lemma}[Consistency] \label{lem:consistency}
If $M_1\subseteq M_2\subseteq M^*$, then $F(M_1)\preceq F(M_2)$.
\end{lemma}

\begin{proof}
Recall that $c_M$ is the longest chain that $M$ finalises. $M_2$ finalises every chain that $M_1$ finalises, since it contains the same messages. By \cref{lem:chains}, the chains that $M_2$ finalises are prefixes of one another, so $c_{M_1}$ is a prefix of $c_{M_2}$. 

Let $b$ be a non-dummy block of $c_{M_1}$ with $s^{M_1}_b[j]=v\neq\und$. We claim that $s^{M_2}_b[j]=v$. If $n-f$ votes for $b$ in $M_1$ have $\rho[j]=v$, the same votes are in $M_2$. Otherwise $v=s_{b'\fld{R}}[j]$ for the first non-dummy block $b'$ after $b$ in $c_{M_1}$, which is also the first one after $b$ in $c_{M_2}$. Then $s^{M_2}_b[j]$ is either $s_{b'\fld{R}}[j]$ or a value on which $n-f$ votes for $b$ in $M_2$ agree, and these are equal by \cref{lem:preservation}.

Hence the transactions that $F(M_1)$ traverses through have the same status given $M_2$, with no $\und$ entry. $F(M_2)$ therefore goes through the same transactions first and appends them.
\end{proof}

\begin{lemma}[Liveness] \label{lem:liveness}
Let $u(\tr)$ be correct and submit $\tr$ to a correct processor $p_k$, and let $p_j$ be correct. Then $\tr\in F(M_j(t))$ for some $t$.
\end{lemma}

\begin{proof}
We show that $\tr$ is in a block $b^*$ of a chain that correct processors finalise, that the entry of $\tr$ in $b^*$ is never decided as $\no$, and that no entry up to $b^*$ stays undecided.

\emph{A finalised block contains $\tr$.} At any time every correct processor is in some view, and views are entered in order, so only finitely many views have been entered by then. Every processor leads infinitely many views, and by \cref{lem:leaders} every correct processor enters every view. So $p_k$ leads a view $h$ that the first correct processor enters after $\GST$ and after $p_k$ has received the submission of $\tr$. By \cref{lem:leaders} again, $p_k$ proposes a block $b$ in view $h$, and every correct processor comes to hold a finalisation for $h$ and a notarised chain ending in $b$. Let $c$ be the parent chain of $b$, so that this chain is $c$ followed by $b$. By the choice of $b\fld{Tr}$, one of two cases holds.
\begin{itemize}
    \item The transaction $\tr$ is in $b$ or in a block of $c$ proposed by $p_k$. Let $b^*$ be that block, with $\tr$ as its $j$-th entry, and let $c^*$ be the chain $c$ followed by $b$.
    \item The transaction $\tr$ is in the log of $p_k$ when it proposes $b$. Let $M'$ be the set of messages that $p_k$ has received by then, so that $\tr\in F(M')$. Then $\tr$ is the $j$-th entry of a non-dummy block $b^*$ of the chain $c^*=c_{M'}$, with $s^{M'}_{b^*}[j]=\yes$.
\end{itemize}
In both cases, $b^*$ is a block of a chain $c^*$ that a subset of $M^*$ finalises.

\emph{Entry $j$ of $b^*$ is never decided as $\no$.} We claim that $s^M_{b^*}[j]\neq\no$ for every $M\subseteq M^*$ such that $c_M$ contains $b^*$.
In the first case, $p_k$ proposed $b^*$. Whenever $p_k$ proposes a block that contains $\tr$, it sends each processor $p_i$ the tag that $u(\tr)$ computed for $p_i$. So every comparison that a correct processor makes for the leader $p_k$ and the transaction $\tr$ succeeds, and every correct processor that votes for $b^*$ reports $\yes$ on entry $j$. At most $f$ processors therefore report $\no$ on entry $j$ in a vote for $b^*$, and $f<n-f$, so no $n-f$ votes for $b^*$ have $\rho[j]=\no$. A notarisation for $b^*$ consists of $n-f$ votes from distinct processors, at least $n-2f\geq2f+1$ of which are from correct processors. So every notarisation for $b^*$ decides $j$ as $\yes$, and the claim follows.

In the second case, suppose that $s^M_{b^*}[j]=v\neq\und$. As shown in the proof of \cref{lem:consistency}, an entry that is not $\und$ keeps its value when further messages of $M^*$ are added. So $s^{M\cup M'}_{b^*}[j]$ equals both $v$ and $s^{M'}_{b^*}[j]=\yes$, and hence $v=\yes$.

\emph{No entry up to $b^*$ stays undecided.} Let $h'$ be a view with a correct leader that is larger than $h$ and than the length of $c^*$. Recall that we chose $h$ so that the first correct processor to enter it does so after $\GST$. A processor goes through the views in order, so it enters $h'$ after it enters $h$. Hence every correct processor enters $h'$ after $\GST$ as well. 
By \cref{lem:leaders}, the leader of $h'$ proposes a block $b'$, and $p_j$ comes to hold a finalisation for $h'$ and a notarised chain ending in $b'$. By \cref{lem:chains}, this chain starts with $c^*$. Let $M=M_j(t)$ for $t$ large enough that $M$ finalises it. Then $c_M$ contains $b^*$ and, after it, the non-dummy block $b'$.

Let $d$ be a non-dummy block of $c_M$ up to $b^*$, other than $b_0$, and let $d'$ be the first non-dummy block after $d$ in $c_M$. Since $d'$ is notarised, a correct processor voted for it, which it does only for a valid proposal. By condition (ii) of a valid proposal, $d'$ carries a notarisation for $d$. So no entry of $d$ is $\und$ given $M$. In particular $s^M_{b^*}[j]\neq\und$, and so $s^M_{b^*}[j]=\yes$ by the previous step. Hence $F(M)$ goes through $b^*$ and appends $\tr$, unless it already contains $\tr$.
\end{proof}

Finally, we bound the probability that Input Authenticity fails.

\begin{lemma}[Input Authenticity] \label{lem:forgery}
Under the assumptions of \cref{thm:main}, in an execution with at most $Q$ transactions contained in the messages of $M^*$, Input Authenticity fails with probability at most
\[
\negl+Q\cdot\Pr[\Bin(n-f,f\cdot2^{-t})\geq f+1].
\]
\end{lemma}

\begin{proof}
By \cref{lem:crypto}, we may consider an execution in which no signature of a correct processor is forged, at a cost of $\negl$ in the bound. Without loss of generality, exactly $f$ processors are Byzantine, since an adversary that controls fewer can be given further processors and let them follow the protocol. Suppose that Input Authenticity fails. Then $\tr\in F(M_1)$ for a set $M_1\subseteq M^*$ of messages that are all received before the correct user $u=u(\tr)$ submits $\tr$ to any processor. So $\tr$ is entry $j$ of a block $b$ with $s^{M_1}_b[j]=\yes$. Whether a set of votes or a notarisation decides this entry, $M_1$ contains at least $\qaccf$ votes for $b$ from distinct processors that report $\yes$ on entry $j$. At least $f+1$ of these votes come from correct processors $p_i$. We say that a correct processor $p_i$ \emph{matches} $\tr$ if, before $u$ submits $\tr$, it compares a tag for $\tr$ that equals $\Trunc_t(\PRF(K_{u,i},\tr))$.

Replace $\PRF(K_{u,i},\cdot)$, for each correct user $u$ and correct processor $p_i$, by an independent random function. There are polynomially many such keys, and they are uniform and independent. So by a hybrid argument over the keys, this changes the probability that Input Authenticity fails by at most $\negl$. A correct user computes tags only for the transactions that it submits. So before $u$ submits $\tr$, the tags $\Trunc_t(\PRF(K_{u,i},\tr))$ of the correct processors $p_i$ are uniform on $\{0,1\}^t$ and independent, and the adversary learns about the tag of $p_i$ only from the comparisons of $p_i$. A correct leader proposes only transactions that it received from their senders, so until then only Byzantine leaders propose $\tr$. Since entries of $\Chk$ are never overwritten, each correct $p_i$ compares at most one tag for $\tr$ for each Byzantine leader, that is, at most $f$ tags. The adversary can adaptively choose guesses for the tag after it has seen earlier reports.

The tag of a correct processor $p_i$ is uniform on $\{0,1\}^t$, and the adversary gets at most $f$ guesses at it. A guess that fails only rules out the value that was guessed. So the adversary guesses the tag of $p_i$ with probability at most $f\cdot2^{-t}$. The tags of the $n-f$ correct processors are independent, and the adversary has to guess at least $f+1$ of them. This happens with probability at most 
\[\Pr[\Bin(n-f,f\cdot2^{-t})\geq f+1].\]
A union bound over at most $Q$ transactions completes the proof.
\end{proof}
Consistency, Liveness and Input Authenticity thus follow from \cref{lem:consistency,lem:liveness,lem:forgery}, which completes the proof.
\end{proof}

%% file: tags.tex
\section{Parameters} \label{sec:tags}

By \cref{thm:main}, Input Authenticity fails with probability at most
\[
\negl+Q\cdot\Pr[\Bin(n-f,f\cdot2^{-t})\geq f+1],
\]
where $Q$ bounds the number of transactions in an execution.

\paragraph{Tag length.} To break Input Authenticity for a transaction, the adversary has to guess the tags of $f+1$ correct processors, and it guesses each of them with probability at most $f\cdot2^{-t}$. There are $\binom{n-f}{f+1}$ sets of $f+1$ correct processors and at most $Q$ transactions, so by a union bound the second term is at most
\[
Q\binom{n-f}{f+1}\big(f\cdot2^{-t}\big)^{f+1}.
\]
This is at most $2^{-\secpar}$ if
\begin{equation} \label{eq:t}
t\geq\frac{\secpar+\log_2 Q+\log_2\binom{n-f}{f+1}}{f+1}+\log_2 f.
\end{equation}
For $n=5f+1$, the binomial coefficient is at most $(4e)^{f+1}$, and \eqref{eq:t} holds if
\[
t\geq\frac{\secpar+\log_2 Q}{f+1}+\log_2 f+3.5.
\]

\paragraph{Optimization: Binding tags to proposers.} \label{sec:opt} We can avoid the $\log_2 f$ term in~\cref{eq:t} by letting the tags depend on the processor that the transaction is submitted to. To submit $\tr$ to $p_k$, its sender $u$ computes the tags
\[
\tg_i=\Trunc_t(\PRF(K_{u,i},\Encode(k,\tr))),
\]
where $\Encode$ is an unambiguous encoding, and only $p_k$ proposes this submission. A processor $p_i$ that votes for a block of the leader $p_k$ compares the tag that it receives for $\tr_j$ with $\Trunc_t(\PRF(K_{u(\tr_j),i},\Encode(k,\tr_j)))$.

The tags for different proposers are now independent. In the proof of \cref{lem:forgery}, a correct processor therefore compares a single tag for each pair $(k,\tr)$, and the comparison succeeds with probability at most $2^{-t}$. A union bound over the at most $fQ$ pairs with $p_k$ Byzantine shows that Input Authenticity fails with probability at most
\[
\negl+fQ\cdot\Pr[\Bin(n-f,2^{-t})\geq f+1].
\]
As above, the second term is at most $2^{-\secpar}$ if
\[
t\geq\frac{\secpar+\log_2 Q+\log_2 f+\log_2\binom{n-f}{f+1}}{f+1}.
\]
The downside of binding tags to proposers is that a user must know which processor will propose its transaction, or compute and send separate tags for every processor that it submits to.

\paragraph{Concrete values.} \Cref{tab:tags} gives the smallest $t$ for which the second term is at most $2^{-\secpar}$, with and without this optimization. We compute it from the binomial tails directly, and not from the two sufficient conditions above.

\begin{table}[H]
\centering
\begin{tblr}{
  colspec = {rrrrrr},
  column{3,5} = {leftsep=2em},
  row{1} = {valign=b},
  row{2} = {valign=b},
}
\toprule
 & & \SetCell[c=2]{c} \Cref{alg:main} & & \SetCell[c=2]{c} {Proposer Tags} & \\
\cmidrule[lr]{3-4}\cmidrule[lr]{5-6}
$f$ & $n$ & {tag length\\(bits)} & {total\\(bytes)} & {tag length\\(bits)} & {total\\(bytes)} \\
\midrule
$1$ & $6$ & $96$ & $72$ & $96$ & $72$ \\
$10$ & $51$ & $24$ & $153$ & $21$ & $134$ \\
$51$ & $256$ & $13$ & $416$ & $7$ & $224$ \\
$100$ & $501$ & $12$ & $752$ & $5$ & $314$ \\
$200$ & $1{,}001$ & $12$ & $1{,}502$ & $4$ & $501$ \\
\bottomrule
\end{tblr}
\caption{The tag length $t$, and total size of the $n$ tags for $\secpar=128$ and $Q=2^{60}$.}
\label{tab:tags}
\end{table}